\documentclass[aps, prd,
superscriptaddress,
nofootinbib,
longbibliography,
amsmath,
amssymb,
10pt
]{revtex4-2} 
\usepackage{mathtools}
\usepackage{amsfonts}
\usepackage{mathrsfs}
\usepackage{bbm}
\usepackage{slashed}
\usepackage{xspace}
\usepackage{amssymb}
\usepackage{cuted}
\usepackage{siunitx}
\usepackage{xspace}
\usepackage[normalem]{ulem}
\usepackage{amsmath, amssymb}
\usepackage{mathtools}
\usepackage{amsmath}
\usepackage[utf8]{inputenc}
\usepackage{graphicx}
\usepackage{cancel}
\usepackage{bbm}
\usepackage{bbold}
\usepackage{color}
\usepackage{comment}
\usepackage{lineno}
\usepackage{dcolumn}   
\usepackage{bm}       
\usepackage{verbatim}
\usepackage[T1]{fontenc}
\usepackage{lipsum}
\usepackage{subcaption}
\usepackage{caption}
\usepackage{float}
\usepackage[newcommands]{ragged2e}
\usepackage{graphicx,caption}
\usepackage{multirow}
\usepackage{tensor}
\usepackage{mathtools}
\let\mathcal\relax
\DeclareMathAlphabet{\mathcal}{OMS}{cmsy}{m}{n}

\usepackage[dvipsnames]{xcolor}
\usepackage[colorlinks = true,
            linkcolor  = RoyalBlue,
            urlcolor   = RoyalBlue,
            citecolor  = RoyalBlue]{hyperref}

\definecolor{myblue}{HTML}{1f77b4}                  
\definecolor{mygreen}{HTML}{2ca02c}
\definecolor{myred}{HTML}{d62728}
\definecolor{mypurple}{HTML}{a243c0}

\newcommand{\ttbolda}[1]{\texttt{#1}\kern-41.7pt\texttt{#1}}
\newcommand{\ttboldb}[1]{\texttt{#1}\kern-37pt\texttt{#1}}

\newcommand{\fluidum}{Fluid\textit{u}M\xspace}
\newcommand{\trento}{T\raisebox{-.5ex}{R}ENTo }
\newcommand{\fastreso}{\textsc{FastReso}\xspace}

\newcommand{\PbPb}         {\mbox{Pb--Pb}\xspace}

\newcommand{\pt}           {\ensuremath{p_{\rm T}}\xspace}

\newcommand{\twosevensixnn}{$\sqrt{s_{\mathrm{NN}}}=2.76$~TeV\xspace}

\usepackage{xcolor}

\begin{document}
\title{Quantifying the thermal resonance contribution to the low-$\pt$ pion yield in heavy-ion collisions at the LHC}

\author{Tim Weinreich}
\email{tweinreic@uni-mainz.de}
\affiliation{Physikalisches Institut, Universität Heidelberg, 69120 Heidelberg, Germany}

\author{Rossana Facen}
\email{r.facen@gsi.de}
\affiliation{Physikalisches Institut, Universität Heidelberg, 69120 Heidelberg, Germany}

\author{Federica Capellino}
\email{f.capellino@gsi.de}
\affiliation{GSI Helmholtzzentrum für Schwerionenforschung,
Planckstrasse 1,  64291 Darmstadt, Germany}

\author{Andrea Dubla}
\email{a.dubla@gsi.de}
\affiliation{GSI Helmholtzzentrum für Schwerionenforschung,
Planckstrasse 1,  64291 Darmstadt, Germany}

\author{Silvia Masciocchi}
\email{s.masciocchi@gsi.de}
\affiliation{Physikalisches Institut, Universität Heidelberg, 69120 Heidelberg, Germany}
\affiliation{GSI Helmholtzzentrum für Schwerionenforschung,
Planckstrasse 1,  64291 Darmstadt, Germany}

\author{Ilya Selyuzhenkov}
\email{ilya.selyuzhenkov@gmail.com}
\affiliation{GSI Helmholtzzentrum für Schwerionenforschung,
Planckstrasse 1,  64291 Darmstadt, Germany}

\date{\today}

\begin{abstract}
Experimental measurements of the transverse momentum spectra in heavy-ion collisions at the LHC and top RHIC energies show an excess of low-transverse-momentum pions compared to state-of-the-art hybrid hydrodynamic model calculations.
Since resonance decays contribute substantially to the pion yield, an incomplete treatment of the experimental uncertainties of the resonance parameters is a possible source of this discrepancy.
In this work, we systematically investigate the sensitivity of the charged pion \pt spectra in \PbPb collisions at $2.76$ TeV in the 0--5\% centrality class to the considered hadron resonance's content and to uncertainties in masses and branching ratios within the \trento + \fluidum + \fastreso framework. 
Our results show that resonance-parameter uncertainties can account for only part of the observed pion excess, indicating that the discrepancy between experimental data and hybrid hydrodynamic calculations at low \pt cannot be explained solely by uncertainties in the hadronic resonance sector and likely requires additional physical mechanisms.

\end{abstract}

\maketitle

\section{Introduction}
\label{sec:introduction}
Ultrarelativistic heavy-ion collisions at the Large Hadron Collider (LHC) and the Relativistic Heavy Ion Collider (RHIC) produce a deconfined state of strongly interacting matter known as the quark–gluon plasma (QGP)~\cite{ALICE-Review, STAR-whitePaper, CMS-whitePaper, PHENIX-whitePaper}.
In recent years, significant theoretical and phenomenological progress has substantially improved our understanding of the evolution of the QGP within the framework of relativistic hydrodynamics~\cite{Jaiswal:2016hex, Huovinen:2006jp, Ollitrault:2007du, Hydro-for-HIC-1, Hydro-for-HIC-2}.
Progress in both theoretical modeling and high-precision experimental measurements enabled an increasingly accurate description of heavy-ion collisions over a wide range of collision energies and system sizes. Viscous hydrodynamics has emerged as the standard framework for interpreting heavy-ion collision (HIC) data, successfully reproducing a broad spectrum of observables, including particle momentum spectra, anisotropic flow coefficients,  and multi-particle correlations~\cite{Hydro-for-HIC-1, Hydro-for-HIC-2}. Recent Bayesian analyses have demonstrated that state-of-the-art hydrodynamic simulations can quantitatively constrain fundamental properties of the QGP from experimental data~\cite{Vermunt:2023QGP, Nijs:2020roc, SteffenBass-NaturePaper, MUSIC-BES_bayesianAnalysis}.
Despite these successes, certain experimental data are still not well described within the current theoretical framework.

In particular, tensions remain in the low-\pt region of the particle spectra.
One of the most prominent examples is the excess of low-\pt pions observed in heavy-ion collisions measured at the LHC~\cite{ALICE:2019hno, ALICE:2021lsv, ALICE:2016dei} and at RHIC~\cite{Adler:2004PHENIX200,Adcox:2002PHENIX130,Adams:2004STAR200,Abelev:2009STAR} for different energies and collision systems compared to hydrodynamic calculations~\cite{PionExcessPaper,Nijs:2020roc,Vermunt:2023QGP,Heffernan:2024Bayesian,Devetak:2020GlobalFits,Dubla:2018QCDHydro,Gale:2013EbE,McDonald:2017Predictions,Mazeliauskas:2020FreezeOut,Heffernan:2024EarlyTimes, Ferreira:2026gqr}.
The origin of this discrepancy remains unclear and indicates limitations of the current theoretical description.

A quantitative characterization of the low-\pt pion excess was presented in our previous work~\cite{PionExcessPaper} through a systematic analysis of identified hadron spectra measured in heavy-ion collisions at the LHC and RHIC.
Using Bayesian inference techniques, simultaneous fits to pion, kaon, and proton spectra were performed to determine the momentum range in which hydrodynamic calculations provide the best description of the experimental data.
Deviations observed outside this range were subsequently interpreted as contributions not captured by the hydrodynamic model.
In particular, a significant excess was identified in the pion spectra within the low-\pt interval of approximately 0.1--0.5 GeV$/c$.
The pion excess, defined as the difference between the measured and hydrodynamically predicted midrapidity pion yields in this low-\pt region, is more commonly expressed in relative terms, normalized to the total measured pion yield integrated over the \pt interval 0.1--2.0 GeV$/c$~\cite{PionExcessPaper}

\begin{equation}
    \mathrm{rel.~pion~excess} = \sum_{\pt = 0.1 \ \mathrm{GeV}/c}^{0.5 \ \mathrm{GeV}/c} \left(\frac{dN}{dy d\pt}_{\rm{data}} - \frac{dN}{dy d \pt}_{\rm{model}} \right) \Bigg/ \sum_{\pt = 0.1 \ \mathrm{GeV}/c}^{2.0 \ \mathrm{GeV}/c} \frac{dN}{dy d \pt}_{\rm{ data}}
\end{equation}
It remains constant as a function of centrality, with a typical value of 10--20\% across different collision systems.
Hydrodynamic calculations account for only about 80--90\% of the total pion production in heavy-ion collisions.
An excess is consistent across all investigated systems and centrality classes, suggesting that the pion yield may receive contributions beyond those captured by thermal production and resonance feed-down alone, and potentially pointing to additional physical mechanisms.

Several possible explanations of the low-\pt pion excess have been proposed, including effects that are not incorporated in conventional hydrodynamic simulations.
The observed enhancement may arise from different mechanisms, each contributing to the modification of the low-\pt pion spectrum.
The formation of a Bose–Einstein–like condensate in heavy-ion collisions could lead to an enhanced occupation of low-momentum states, potentially resulting in a macroscopic population of these states and an increased abundance of low-$\pt$ pions~\cite{BEC-QGP,Begun:2016cva}.
A potential contribution may arise from critical dynamics in the vicinity of a second-order phase transition in QCD.
Given that the quark-gluon plasma undergoes a rapid chiral crossover, the associated order-parameter dynamics may become parametrically slow, requiring the inclusion of additional slow modes beyond conventional hydrodynamics.
In this context, the appropriate effective description is the coupled dynamics of pions and the chiral order parameter~\cite{Florio:2025lvu, Florio:2025zqv}.
Recently, a Bayesian analysis including a reweighting of the spectra motivated by either a Bose-Einstein condensate or the critical dynamics of chiral symmetry breaking was shown to improve the agreement with experimental data~\cite{Ferreira:2026gqr}.
In recent work~\cite{Bruschke:2025wny}, it was discussed that a partially restored chiral condensate on the freeze-out surface has the potential to explain
the abundance of pions produced over the expectation from thermal sources.
The partially restored condensate is the result of the chiral phase transition, displacing the condensate field from its vacuum expectation value in the QGP.
This displacement was used to calculate the coherent spectrum of the $f_0(500)$-resonance on the freeze-out hypersurface, and in turn its contribution to the pion spectrum through resonance decays.
This contribution can qualitatively explain the low-momentum pion excess and calls for its inclusion in future global fits of experimental data.
An extension of the blast-wave model with the introduction of a pion effective chemical potential has also been recently proposed to phenomenologically explain the excess~\cite{Vitiuk:2024cor}.
A further possible source of the pion excess arises from uncertainties in determining the contribution from the feed-down of thermally produced hadronic resonances in HIC models.
In particular, models typically neglect systematic uncertainties in resonance properties, including masses, total decay widths, and branching ratios.
Moreover, consistently implementing finite resonance widths can significantly affect the shape of the pion transverse momentum spectrum.
These effects can lead to an overall enhancement of pion yields and induce broader structures in the spectra, most prominently in the low-\pt region~\cite{rho-effects,Coc:2026xfe}.

This work presents a systematic study of the sensitivity of low-$p_T$ pion production in heavy-ion collisions (HICs) to uncertainties in the hadronic resonance sector.
We investigate the effects of experimental uncertainties in resonance masses and branching ratios within established resonance lists, as well as the contribution of the broad scalar resonance $f_0(500)$.
The $f_0(500)$ meson exhibits the largest width-to-mass ratio among the resonances considered.
However, given the here observed limited impact of its finite width on the low-$p_T$ pion excess, in the current study we do not extend the treatment of finite-width effects to the full resonance list.
The variations of the pion spectra and the low-$\pt$ pion excess after considering resonance parameter uncertainties are quantified.

\section{Modeling heavy-ion collisions and thermal resonance contributions}
\label{sec:strategy/methodology}
Heavy-ion collision dynamics is modeled using the hybrid framework developed in Refs.~\cite{Fluidum1, Fluidum2, Vermunt:2023QGP}.
Initial entropy density profiles are generated with the \trento model~\cite{Trento}, which provides an effective parameterization of the initial collision geometry based on participant nucleon thickness functions.
The subsequent space-time evolution of the medium is described within the framework of second-order relativistic viscous hydrodynamics as implemented in \fluidum~\cite{Fluidum1, Fluidum2}.
The hydrodynamic evolution is initialized at a proper time ($\tau_0$) and incorporates both shear and bulk viscous effects through the transport coefficients $(\eta/s)_\text{min}$ and $(\zeta/s)_\text{max}$ in the respective viscosity-to-entropy ratio parametrizations taken from Ref.~\cite{Transport_Coefficients_Denicol_2014}.
Hadronization is performed on a freeze-out hypersurface using the Cooper--Frye prescription~\cite{Cooper-Frye}.
The hadronic stage between chemical and kinetic freeze-out is treated within the framework of partial chemical equilibrium (PCE)~\cite{Huovinen:2007xh}, eliminating the need for an explicit hadronic afterburner.
Contributions from resonance decays to the final-state hadron spectra are calculated using \fastreso~\cite{Mazeliauskas:2018irt}.
In its standard implementation, \fastreso\ treats resonance decays as isotropic two- and three-body processes.
The standard implementation assumes constant matrix elements and neglects parents' polarization.
The model parameters employed in this study are taken from the Bayesian analysis presented in Ref.~\cite{PionExcessPaper}.
The corresponding maximum a posteriori (MAP) parameter values and their uncertainties are summarized in Tab.~\ref{tab:FreeParams}.

\begin{table}[h!]
    \centering
    \renewcommand\arraystretch{1.3}
    \begin{tabular}{c|c|c}
        Parameter & Description & Value\\ \hline \hline
        $\tau_0$ [fm/c] & Hydro initialization time & $0.92^{+0.20}_{-0.34}$  \\ \hline
        $N$ & Entropy normalization & $34.5^{+3.1}_{-3.6}$ \\ \hline
        $(\zeta/s)_\text{max}$ & Bulk viscosity over entropy density (maximum)& $0.018^{+0.012}_{-0.010}$ \\ \hline
        $(\eta/s)_\text{min}$ & Shear viscosity over entropy density (minimum)& $0.55^{+0.13}_{-0.29}$ \\ \hline
        $T_\text{chem}$ [MeV] & Chemical freeze-out temperature & $145^{+2}_{-1}$ \\ \hline
        $T_\text{kin}$ [MeV] & Kinetic freeze-out temperature & $122^{+3}_{-2}$ \\
    \end{tabular}
    \caption{Maximum a posteriori values of model parameters from the Bayesian calibration of the \trento + \fluidum + \fastreso framework \cite{PionExcessPaper}.}
    \label{tab:FreeParams}
\end{table}

\begin{figure}[h]
    \centering
    \includegraphics[width=0.65\linewidth]{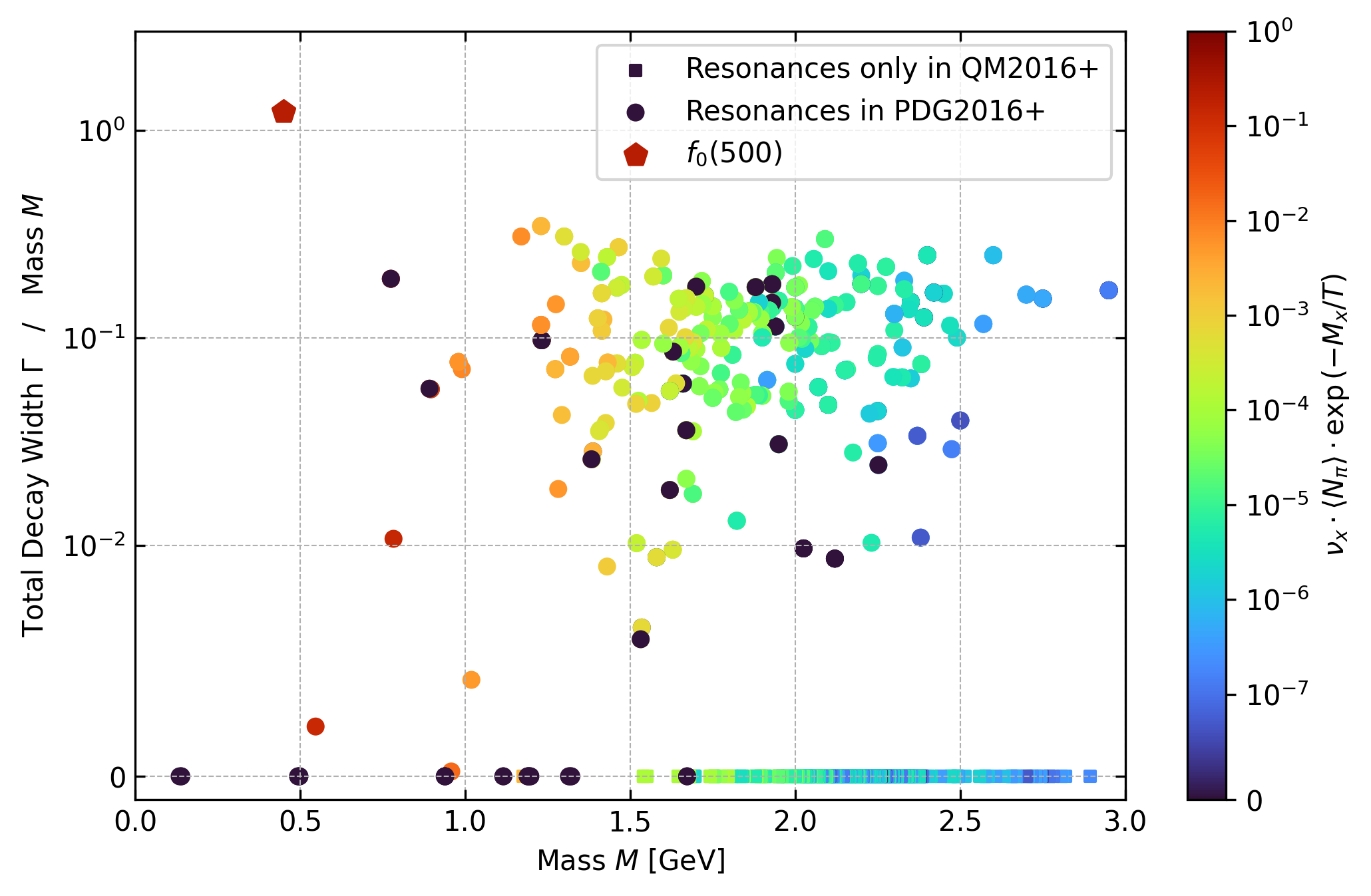}
    \caption{
    Estimated relative fraction of the thermal contribution from individual resonances to the charged pion production (color scale) as a function of the resonance mass, $M$, and total decay width, $\Gamma$, divided by its mass. Distributions are shown for the \texttt{PDG2016+} list (circles), the added quark-model resonances from the \texttt{QM2016+} list (squares), and the $f_0(500)$ resonance (pentagon).}
    \label{fig:WidthMassRatio}
\end{figure}

In our study of the thermal resonance contribution we consider two commonly used resonance lists, \texttt{PDG2016+} and \texttt{QM2016+}~\cite{Alba:2020jir, ParticleListsPaper2, ParticleListsPaper3}.
The \texttt{PDG2016+} list comprises all hadronic states reported by the Particle Data Group (PDG)~\cite{ParticleDataGroup2026}, including resonances with different confidence ratings.
The \texttt{QM2016+} list extends this set with resonances predicted by the Quark Models~\cite{QuarkModelResonances1, QuarkModelResonance2}.
Relative to the \texttt{PDG2016+} list, it contains approximately double the number of states which substantially increases the number of available decay feeding into the final-state pions.

A special attention in our work is given to the $f_0(500)$, the lightest known scalar resonance, which decays predominantly into two pions~\cite{PDG2024,f0Review}.
Due to its mass being close to the pion production threshold, $f_0(500)$ decay could significantly modify the low-$\pt$ pion yield, setting it qualitatively apart from other resonances included in the extensive \texttt{QM2016+} list.
Theoretically, non-thermal coherent excitations associated with critical chiral fluctuations are frequently identified with the $f_0(500)$ mode~\cite{f0Review,Bruschke:2025wny}, and being proposed as a possible origin of the observed low-\pt pion excess.
Our  study of the contribution from a thermally produced $f_0(500)$ to the pion spectrum is complementary to such non-thermal production mechanisms.

Figure~\ref{fig:WidthMassRatio} shows the distribution of the mass ($M$) and the decay width normalized to the mass ($\Gamma/M$) of the resonances considered in our work.
It includes properties of the resonances from the \texttt{PDG2016+} (circles) and \texttt{QM2016+} (squares), as well as  separately shown that for $f_0(500)$ (pentagon symbol).
The color scale indicates for each resonance its relative thermal contribution to the total charged pion production.
It is estimated as the product of thermal exponent, exp$(-M/T)$, of a given resonance mass $M$, an average number of produced pions, $\langle N_\pi \rangle$, and the resonance spin degeneracy factor, $\nu_x$.
For resonances that do not decay into pions, this contribution is zero.
As it can be seen from Fig.~\ref{fig:WidthMassRatio}, the relative thermal contribution of $f_0(500)$ is about $18.4$\%, while individual relative contributions from additional resonances included in the \texttt{QM2016+} have values below fraction of a percent.

\section{Procedure to quantify thermal resonances contributions}
\label{sec:strategy/methodology}
Thermal resonance contribution to the yield of pions at low-\pt is probed by varying the list of included resonances and their properties, such as mass and branching ratio, according to the known uncertainties for individual resonances.
Below we describe the procedure based on the \trento + \fluidum + \fastreso framework, which is used to quantify the contribution to the pion spectrum from thermal production of resonances included in the \texttt{PDG2016+} and \texttt{QM2016+} lists.
Effect of the resonance widths is estimated separately using the $f_0(500)$ and discussed in Sec.~\ref{sec:f0_contribution}. \\
For experimentally established resonances in the \texttt{PDG2016+} list, uncertainties on masses and branching ratios are taken from the PDG compilation~\cite{ParticleDataGroup2026}.
Quoted one-standard-deviation uncertainties are treated as Gaussian and propagated accordingly.
For resonances with asymmetric uncertainties or incomplete experimental information, the reported parameter ranges are used directly to define the corresponding variations.
However, experimental uncertainty information is not available for all resonances and decay channels, particularly for poorly established states and for those introduced in the \texttt{QM2016+} list.
In such cases, an effective relative uncertainty of 50\% is assigned to the corresponding parameters.
This choice reflects the large ambiguity associated with poorly constrained or theoretically motivated quantities and provides a consistent treatment across all resonances.
\autoref{tab:RetreivedUncertainties} provides an overview of the assigned mass and branching ratio uncertainties for resonances in the \texttt{PDG2016+} and \texttt{QM2016+} lists.
The PDG confidence levels indicate the evidence of existence for each reported state.
Notably, states with only a ** or * rating are not included in the annual review, and no experimental uncertainty could be retrieved.

\begin{table}[h!]
\centering
\renewcommand\arraystretch{1.3}
    \begin{tabular}{c||c|c|c|c}
    Resonance List & PDG Confidence Levels & No. of Resonances & Mass Uncertainties & BR Uncertainties \\ \hline \hline
    \multirow{3}{*}{\texttt{PDG2016+}} & **** \& *** &  \multirow{2}{*}{561 of 713} & \multirow{2}{*}{from PDG} & from PDG \\ \cline{2-2} \cline{5-5}
    & + qualitative BR: "seen", "dominant" &  &  & 50\%\\ \cline{2-5}
    & ** \& * (not included in Review) & 152 of 713 & 50\% & 50\% \\ \hline
    \texttt{QM2016+} & only theoretical & 779 of 1492 & 50\% & 50\% \\
    \cline{1-5}
    {\texttt{$f_0$(500)}}& only theoretical & 1 & M = $449+22(-16)$ & pion decays only \\
    \end{tabular}
\caption{Assignment of mass and branching-ratio uncertainties for resonances in the \texttt{PDG2016+} and \texttt{QM2016+} lists, and $f_0$(500). Experimental uncertainties from the PDG are used whenever available, otherwise, a relative uncertainty of 50\% is assigned. The PDG confidence levels *** \& **** indicate that the existence of the corresponding resonance is very likely to certain. Conversely, for ** \& * states, the evidence of existence is only minor to poor \cite{ParticleDataGroup2026}.}
\label{tab:RetreivedUncertainties}
\end{table}

\begin{figure}[t]
    \centering
    \includegraphics[width=0.9\linewidth]{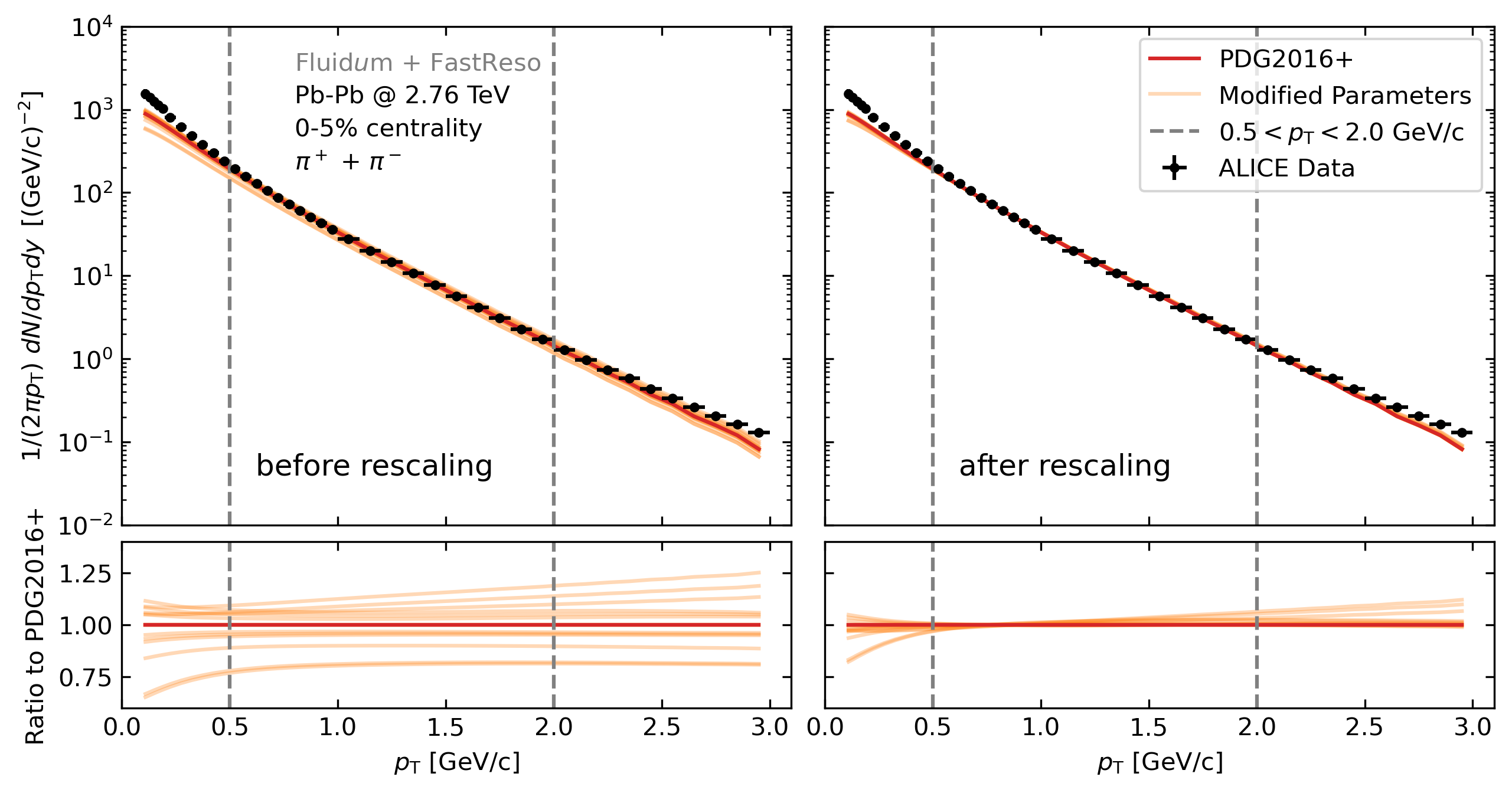}
    \caption{Illustration of the rescaling procedure for a set of modified resonance configurations wrt. the defined reference spectrum. For comparison, experimental charged pion spectra from ALICE for \PbPb collisions at \twosevensixnn for 0-5\% centrality are shown.
    \textbf{Top panels:} Predicted transverse momentum spectra before (left) and after (right) rescaling.
    The dashed vertical lines indicate the normalization interval $0.5 < \pt < 2.0$~GeV/$c$.
    \textbf{Bottom panels:} Ratio of the modified spectra to the red reference spectrum.}
    \label{fig:RescalingProcedure}
\end{figure}

As a baseline, a reference pion spectrum is calculated using the default \texttt{PDG2016+} resonance list with fixed parameter values for Pb--Pb collisions at \twosevensixnn in the 0--5\% centrality class.
The underlying hydrodynamic model parameters are taken from Tab.~\ref{tab:FreeParams} and are kept fixed throughout this study.
In the left panel of Fig.~\ref{fig:RescalingProcedure}, the baseline calculation for the pion spectra is shown (red line), together with a few other spectra obtained from modified resonance configurations (orange lines).
The corresponding experimental reference data are taken from the ALICE measurement reported in Ref.~\cite{ALICE-PbPb-2.76-Data}.
The lower panel displays the corresponding ratio of the modified spectra to the baseline.
Variations of the resonance parameters are found to predominantly induce global shifts in the overall normalization of the pion spectra, while leaving their shapes mostly unchanged.
This observation motivates retaining the hydrodynamic model parameters fixed at the values obtained in our previous Bayesian analysis~\cite{PionExcessPaper}, rather than performing a new global fit for each modified resonance configuration.
However, to disentangle these normalization effects from genuine spectral shape modifications, all modified spectra are rescaled to match the reference yield in the intermediate \pt interval (0.5 $<$ \pt $<$ 2.0 GeV$/c$), where the default model configuration provides a reliable description of the data, as discussed in Ref.~\cite{PionExcessPaper}.
The effect of this rescaling procedure is illustrated in the right panel of Fig.~\ref{fig:RescalingProcedure}.
After applying the rescaling, all spectra are aligned in the intermediate $\pt$ interval $0.5 < \pt < 2.0$~GeV$/c$, and systematic \pt-dependent deviations from the reference spectrum are isolated from global shifts of the spectra.
All results presented in the following are rescaled relative to the reference spectrum to quantify the sensitivity of low-\pt pion production to uncertainties in resonance masses and branching ratios.

\section{Results}
\label{sec:results}
This section presents our results for the \pt-differential pion yield modification from thermal production of resonances included in the \texttt{PDG2016+} and \texttt{QM2016+} lists, and separately from the $f_0(500)$.
These result are then compared to the \pt-integrated pion excess previously extracted from ALICE experimental data~\cite{PionExcessPaper} based on the \trento + \fluidum + \fastreso framework.

\subsection{Contribution from the thermal production of broad ${f_0(500)}$}
\label{sec:f0_contribution}

The $f_0(500)$ is added to the \texttt{PDG2016+} list with a mass of $M=449^{+22}_{-16}$ MeV \cite{PDG2024} and is assumed to decay exclusively into pions (see Tab.~\ref{tab:RetreivedUncertainties}).
A particular feature of the $f_0(500)$ is its large decay width, $\Gamma \approx 550$ MeV \cite{PDG2024}, as shown before in Fig.~\ref{fig:WidthMassRatio}.
The $f_0(500)$ clearly occupies an exceptional position among all considered resonances with one of the largest expected contributions to the pion spectra.
While most experimentally established resonances satisfy $\Gamma/M \ll 1$, the $f_0(500)$ exhibits a width that exceeds its quoted mass with $\Gamma/M \approx 1.2$.
To quantify the potential impact, two implementations of the $f_0(500)$ are investigated.
In the first implementation, the resonance is treated identically to all other states in \fastreso, using only its nominal mass value.
In the second implementation, finite-width effects are incorporated through a Sill spectral function \cite{Bruschke:2025wny},

\begin{equation}
    \rho(\mu^2) = -\mathrm{Im} \left( \frac{1} {\mu^2-M^2+i\Gamma\sqrt{\mu^2-4m_\pi^2}} \right) \theta(\mu^2-4m_\pi^2) \,,
    \label{eq:SillParameterization}
\end{equation}
where $\theta$ represents the Heaviside step function.
The continuous spectral function is approximated by a set of representative mass values obtained from equal-probability quantiles of the cumulative distribution.
Separate \fastreso calculations are performed for each sampled mass and subsequently averaged, providing a numerical approximation to the convolution over the resonance mass distribution. 
This procedure allows the effects of the exceptionally large decay width of the $f_0(500)$ to be quantified.
The resulting spectra can therefore be compared directly to the default \texttt{PDG2016+} list to assess the potential role of the $f_0(500)$ in the production of low-$\pt$ pions.
We note that the finite-width effects on the final pion \pt distribution have also been tested with a relativistic and nonrelativistic Breit-Wigner~\cite{Andronic:2005yp,Vovchenko:2018fmh}, providing the same effect within less than 1$\%$ discrepancy. We therefore exclude that the effect depends strongly on the specific parametrization of $\rho$'s functional form.

\begin{figure}[t]
    \centering
    \includegraphics[width=0.5\textwidth]{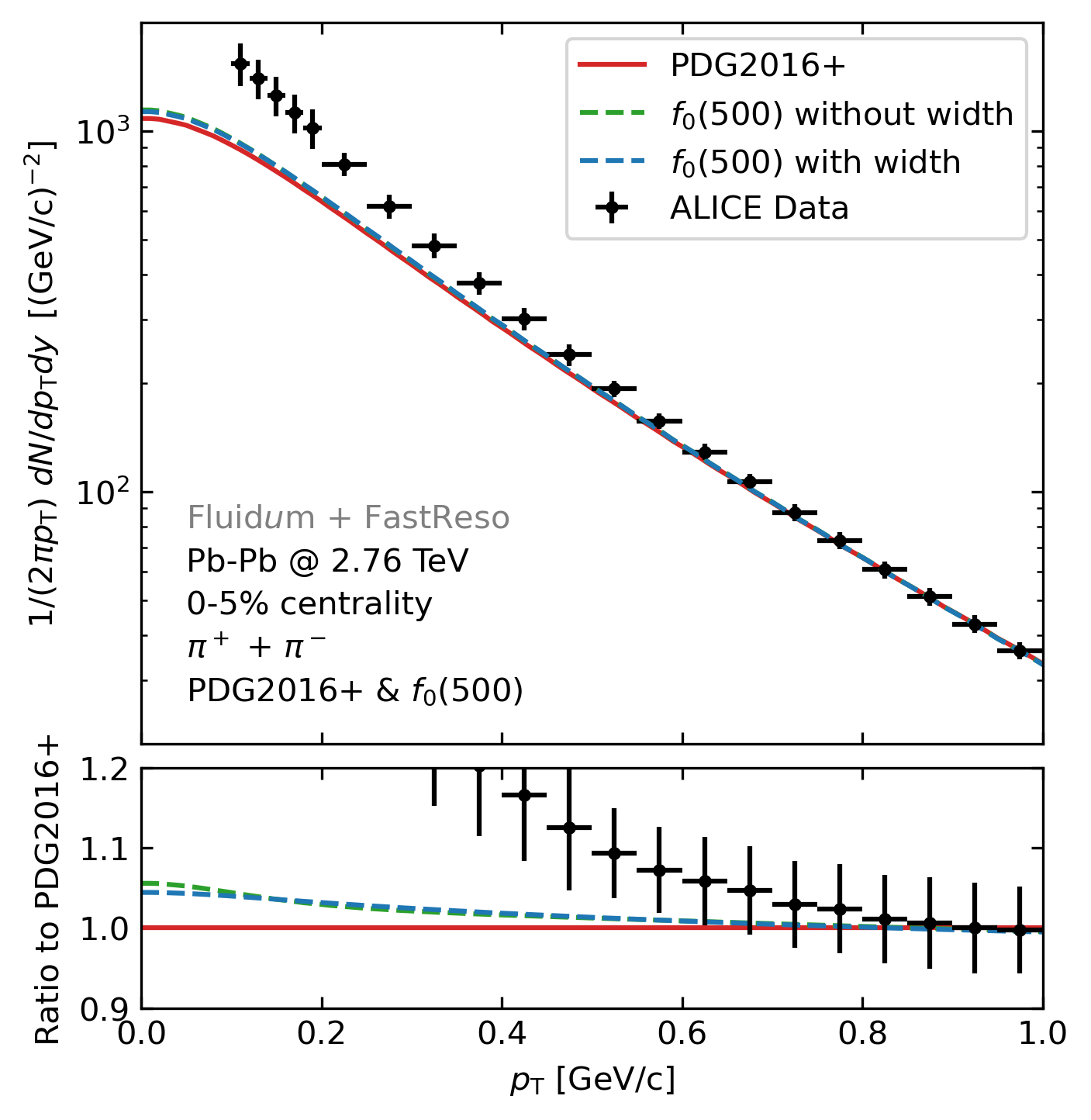}
    \caption{Rescaled $\pt$ spectra of charged pions and ratios to the reference spectrum for the  \texttt{PDG2016+} list with added $f_0(500)$. The green lines show the default \fastreso implementation, compared with the blue lines, which show a statistical treatment of the $f_0(500)$ decay width.}
    \label{fig:f0Results}
\end{figure}

Fig. \ref{fig:f0Results} shows that the effect is localized almost entirely below $\pt \approx 0.5$ GeV/$c$.
With respect to the pion spectrum obtained with the default \texttt{PDG2016+} particle list, the additional resonance contribution enhances the pion spectra at $\pt =0$ by up to $\sim 7\%$ for the fixed-mass treatment and by up to $\sim 5\%$ when the finite decay width is included.
Apart from a modest reduction in the size of the effect, the two implementations exhibit very similar behavior, indicating that the dominant contribution arises from the existence and low mass of the resonance itself rather than from details of its broad spectral distribution.
Since the treatment of the finite decay width should give the largest effect for the $f_0(500)$, it is expected that the details of the spectral distribution matter even less for all other considered resonances.

The effect of including finite widths for other resonances in \fastreso was recently explored in Ref.~\cite{Coc:2026xfe}, as well as the dependence of the final particle yield on the details of the spectral function's parametrization.
Despite an improvement in the spectral shape description, the pion excess is still not accounted for.
In view of these results, the effect is expected to be smaller than that from branching ratio and resonance mass uncertainties, justifying a zero-width approach for the other resonances throughout the rest of this work.

\subsection{Mass and branching ratio uncertainties, and resonance list variations}

In the following, we quantify the impact of varying particles' masses and branching ratios in the \texttt{PDG2016+} and \texttt{QM2016+} lists.
All resonance parameters are varied simultaneously to the extreme values (3$\sigma$) allowed by their respective uncertainty intervals.
Specifically, each parameter is shifted by a fixed number of $\sigma$ ($\pm n\sigma$), with $n=1,2,3$ and $\sigma$ denoting the corresponding uncertainty.
This procedure, although neglecting possible correlation effects in the parameters' variations, provides an estimate of the largest modifications to pion production that can arise from uncertainties in the resonance sector.

For resonance masses, variations are constrained to maintain kinematic accessibility of all decay channels. Specifically, the parent mass is required to satisfy $M_\text{mother} \geq \sum_{i\in\text{daughters}} M_i$, and any variation violating this condition is truncated at the corresponding kinematic threshold.
In the \texttt{PDG2016+} list, this affects approximately 280 of the 713 resonances when 3$\sigma$ variations are applied.
Branching ratios are varied independently within [0,1], without enforcing the normalization constraint $\sum_i \textsc{BR}_i = 1$.
This allows coherent variations across all decay channels, and yields an estimate of the maximal systematic impact, effectively providing an upper bound on the impact of resonance-parameter uncertainties on pion spectra.

\begin{figure}[t]
    \centering
    \includegraphics[width=0.48\textwidth]{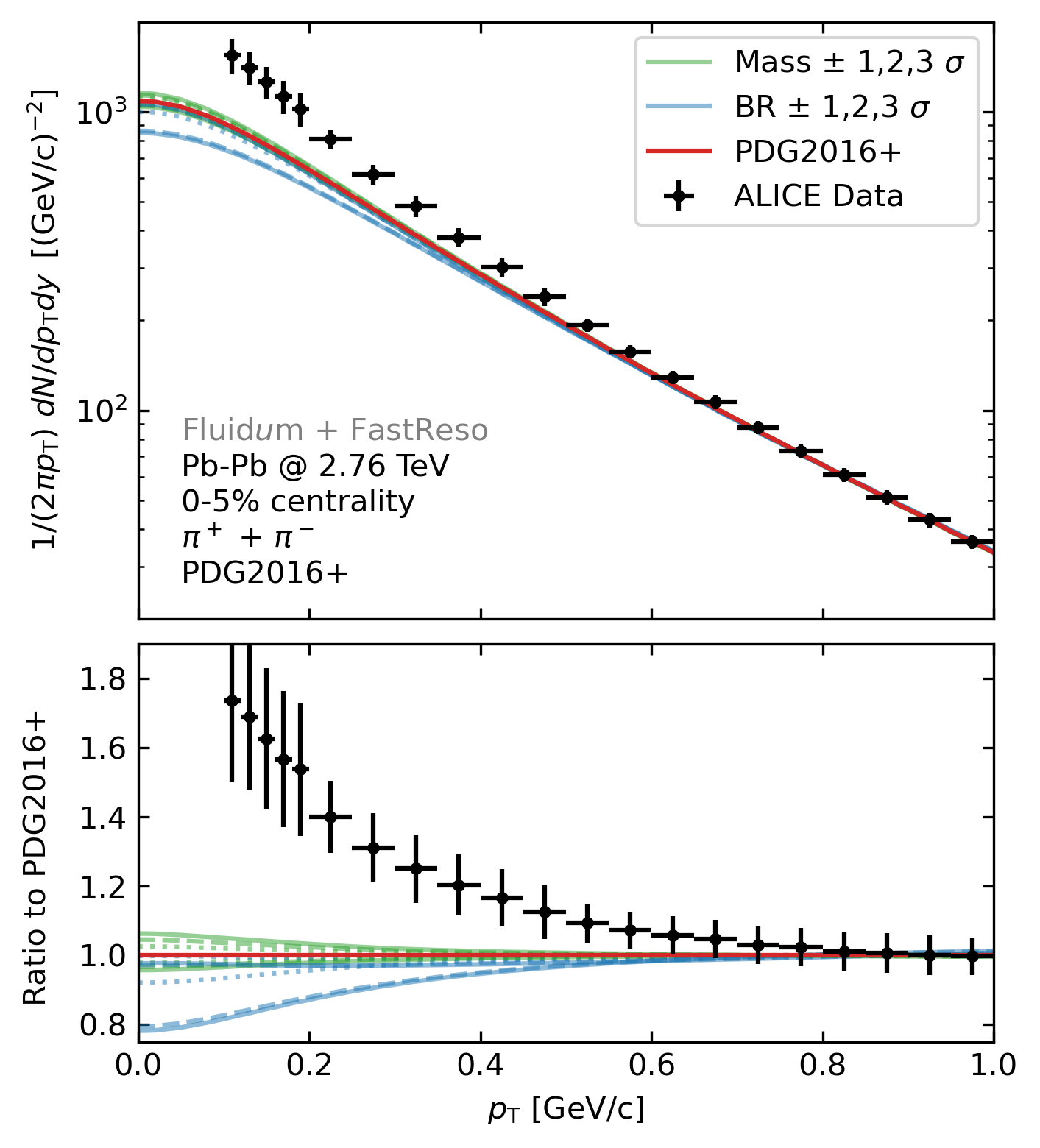}
    \hfill
    \includegraphics[width=0.48\textwidth]{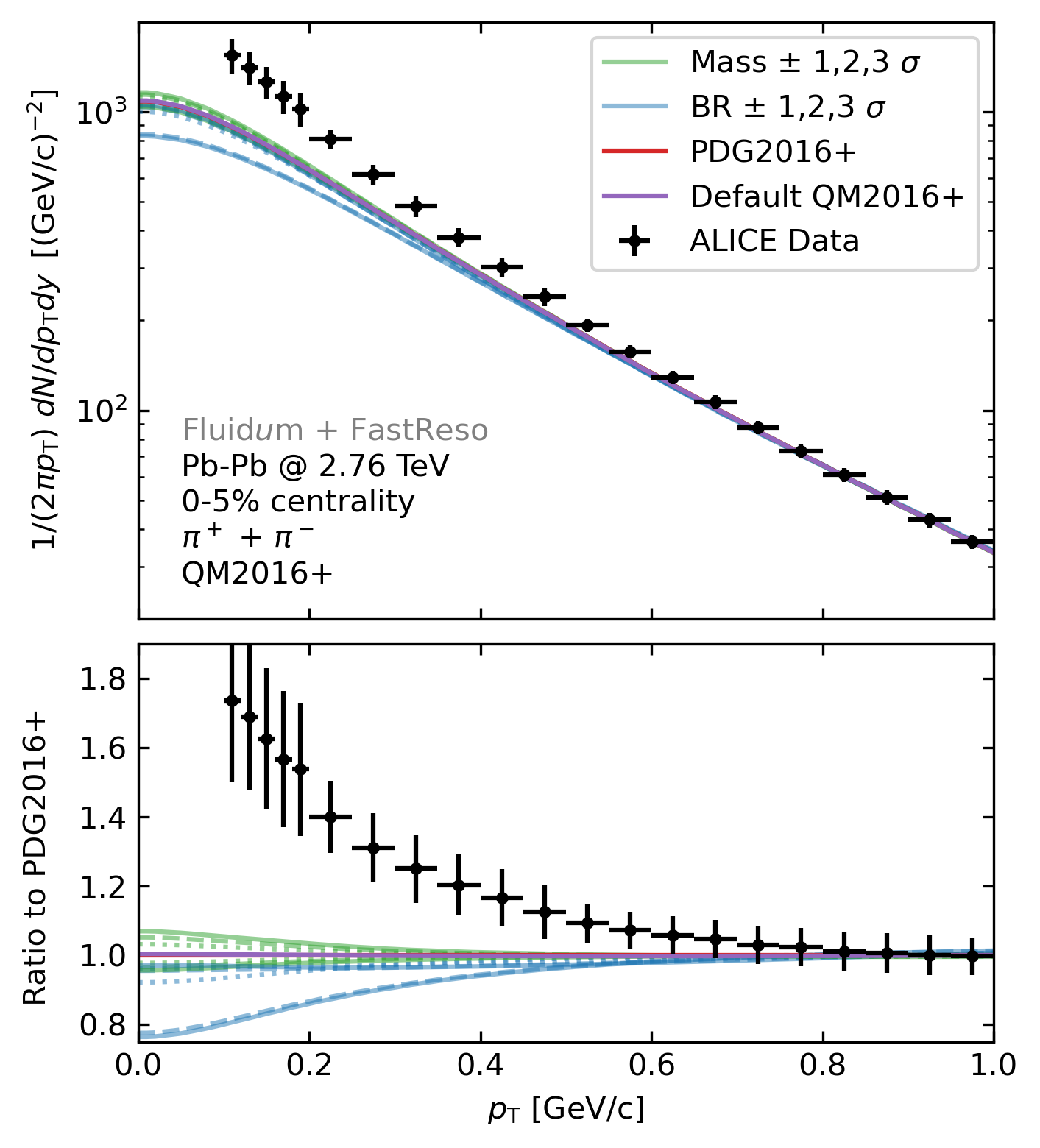}
    \caption{Rescaled \pt spectra of charged pions and ratios to the reference spectrum for simultaneous variations of resonance parameters for the investigated resonance list. The $\pm 1,2,3 \,\, \sigma$ variations are shown with dotted, dashed, and solid lines respectively.
    \textbf{Left panel:} Results for parameter variations of the \texttt{PDG2016+} list.
    \textbf{Right panel:} Results for parameter variations of the \texttt{QM2016+} list.}
    \label{fig:EdgeResults}
\end{figure}

The left panel of Fig.~\ref{fig:EdgeResults} shows the \pt spectra obtained using the \texttt{PDG2016+} resonance list, including systematic variations in the mass and branching ratio uncertainties.
The lower panels show the ratios of the obtained spectra and the experimental data to the reference spectrum.
After applying the rescaling procedure, the resulting deviations from the reference spectrum are predominantly confined to the low-\pt region.

Increasing all resonance masses (green lines below the \texttt{PDG2016+} reference calculations) leads to a suppression of the low-\pt pion spectra, whereas decreasing the masses (green lines above the \texttt{PDG2016+} reference calculations) enhances the low-\pt spectra and correspondingly slightly reduces the excess.
This behaviour can be understood qualitatively in terms of thermal production weights and decay kinematics.
In particular, lower resonance masses reduce the available decay phase space and shift daughter pions toward smaller transverse momenta, while higher resonance masses increase the available phase space and have the opposite effect, leading to a relative hardening of the pion spectrum.

Branching ratio variations (blue lines) lead to slightly larger modifications of the spectral shape.
In contrast to the mass variations, no equally clear systematic trend between positive and negative variations is observed.
Nevertheless, all branching ratio variations cases remain at or below the reference spectrum in the low-$\pt$ region, implying that the corresponding pion excess either remains nearly unchanged or increases slightly.
None of the investigated branching ratio variations produces a significant enhancement of the low-$\pt$ pion yield relative to the reference spectrum.

To assess the impact of the chosen particle list on the pion excess, the same analysis is repeated for the extended \texttt{QM2016+} resonance list.
The resulting \pt spectra are shown in the right panel of Fig. \ref{fig:EdgeResults}.
Here, the purple curve corresponds to the default \texttt{QM2016+} list without additional parameter variations and is compared directly to the red reference spectrum obtained from the default \texttt{PDG2016+} list.
After rescaling, only a minor enhancement of the \texttt{QM2016+} spectrum appears at low $\pt$, corresponding to a deviation of less than $1\%$ at $\pt=0$ with respect to the pion spectrum calculated from the \texttt{PDG2016+} list.
This result can be explained by the fact that the additional resonances in the \texttt{QM2016+} are predominantly heavy states, which are thermally suppressed.
Therefore, these resonances are not expected to significantly affect the spectrum shape of pions, especially at low-$p_{\mathrm{T}}$.

The same trends observed for the \texttt{PDG2016+} list under variations of masses and branching ratios are found for the \texttt{QM2016+} resonance list.
Despite the substantially larger number of resonances included in the \texttt{QM2016+} list, and the comparatively large uncertainties assigned to the additional quark-model states, modifications to the pion spectra remain limited to only a few percent with respect to the \texttt{PDG2016+} spectrum in the low-\pt region, even under the 3$\sigma$ variations.

Overall, the results obtained for both resonance lists consistently indicate that parameter variations due to uncertainties in resonance masses and branching ratios are insufficient to describe the measured low-\pt pion spectra.
These findings indicate that the discrepancy between measured and predicted low-\pt pion spectra is unlikely to originate solely from uncertainties in the hadronic resonance sector.

\subsection{Comparison with the \pt-integrated excess extracted from ALICE data}
\label{sec:comparisonPtIntegrated}

\begin{figure}[th]
    \centering
    \includegraphics[width=0.55\linewidth]{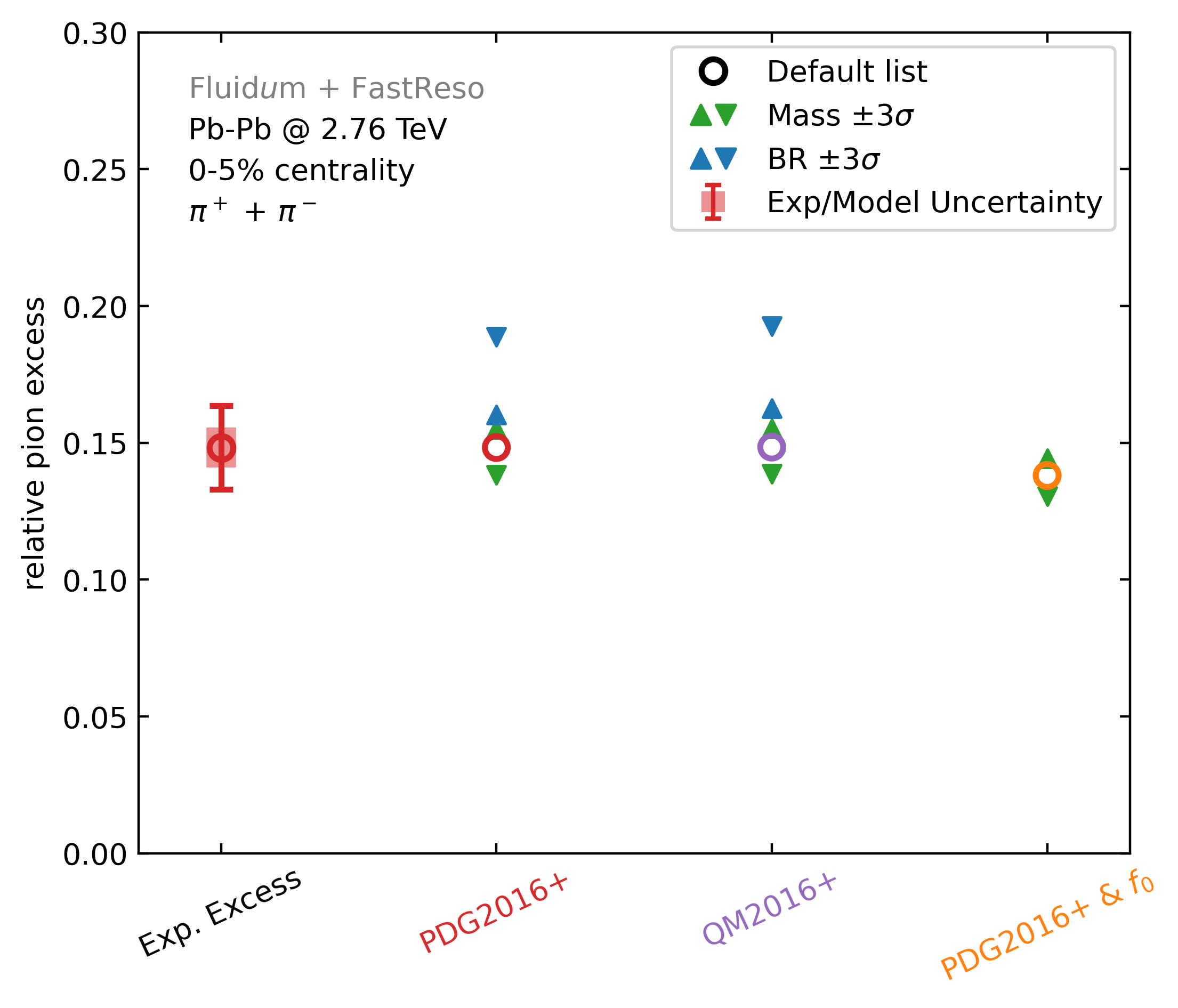}
    \caption{Relative pion excess values for the default \texttt{PDG2016+} and \texttt{QM2016+} resonance lists together with the 3$\sigma$ edge cases for branching ratio and mass variations. In addition, the pion excess values are shown for the \texttt{PDG2016+} list with an added $f_0(500)$, for the default and $\pm 3 \sigma$ edge masses of the $f_0(500)$.}
    \label{fig:pion_excess_overview}
\end{figure}

A summary of the resulting relative pion excess values for the maximum 3$\sigma$ edge cases is shown in Fig. \ref{fig:pion_excess_overview}.
For the \texttt{PDG2016+} resonance list, simultaneous variations of all resonance masses and branching ratios produce only modest modifications of the low-$p_T$ pion spectra.
The largest reduction of the relative pion excess is observed to be about $2$ percentage points out of the full $15\%$ excess in the case of reduced resonance masses.
Variations of the branching ratios does not explain the enhancement of the low-\pt pion yield and thus do not reduce the pion excess.
Extending the resonance spectrum to the \texttt{QM2016+} list and assigning conservative uncertainties to the additional quark model states does not qualitatively alter this conclusion.
Despite the substantially larger number of resonances, with large parameter uncertainties, the resulting low-\pt pion spectra remain similar to the one obtained with the \texttt{PDG2016+} list.
The reason for this lies mainly in the thermal suppression of such resonances due to their large mass.
The largest effect is observed for the inclusion of the $f_0(500)$ resonance.
Due to its low mass and dominant decay into pions, its inclusion reduces the pion excess by up to approximately $3$ percent, depending on the assumed resonance mass.
A finite-width treatment based on the Sill spectral function leads to quantitatively smaller effects and does not modify the overall conclusions.

\section{Summary}
\label{sec:Conclusion}
In this work, the first systematic study of the sensitivity of low-$p_T$ pion production in heavy-ion collisions to uncertainties in the hadronic resonance sector is presented.
The impact of resonance mass and branching-ratio uncertainties using edge variations of the \texttt{PDG2016+} and \texttt{QM2016+} resonance lists, as well as the effect of including the broad scalar resonance $f_0(500)$, was investigated. 
Our results demonstrate that uncertainties in masses and branching ratios of the resonance content in two established lists, as well as the inclusion of a thermally produced $f_0(500)$ resonance, are unable to account for the tension observed between the experimentally measured low-\pt pion yield and hydrodynamic simulations \cite{PionExcessPaper}.
The origin of the excess pion, therefore, likely involves additional physical mechanisms beyond the thermal resonance contribution.

\section*{Acknowledgments}
The authors thank Eduardo Grossi for insightful discussions.
This work is part of and supported by the DFG Collaborative Research Centre ``SFB 1225 (ISOQUANT)''.
Computational resources have been provided by the GSI Helmholtzzentrum f{\"u}r  Schwerionenforschung. 

\bibliographystyle{apsrev4-2}
\bibliography{ref}

\appendix
\end{document}